\documentclass[twocolumn,nopacs,floatfix,amsmath,nofootinbib,amssymb,preprintnumbers]{revtex4-2}
\usepackage[T1]{fontenc}
\usepackage{amsmath,amssymb,bm,graphicx}
\usepackage[colorlinks=true,linkcolor=blue,citecolor=blue,urlcolor=blue]{hyperref}

\makeatletter
 {\end{minipage}\par\addvspace{\intextsep}}
\makeatother

\begin{document}

\preprint{ADP-26-20/T1317}
\title{Revisiting Recoil Effects in Low-Energy Kaon-Deuteron Scattering}

\author{Tian-Rong Cheng$^{1,2,3}$}
\email{chengtianrong@sjtu.edu.cn}

\author{Zhan-Wei Liu$^{1,4}$}\email{liuzhanwei@lzu.edu.cn}

\author{Anthony~W.~Thomas$^5$}\email{anthony.thomas@adelaide.edu.au}

\affiliation
{
    $^1$School of Physical Science and Technology, Lanzhou University, Lanzhou 730000, China\\
    $^2$State Key Laboratory of Dark Matter Physics, Tsung-Dao Lee Institute, Shanghai Jiao Tong University, Shanghai 201210, China\\
    $^3$Shanghai Key Laboratory for Particle Physics and Cosmology, Key Laboratory for Particle Astrophysics and Cosmology (MOE), School of Physics and Astronomy, Shanghai Jiao Tong University, Shanghai 201210, China\\
    $^4$Lanzhou Center for Theoretical Physics, MoE Frontiers Science Center for Rare Isotopes, Key Laboratory of Quantum Theory and Applications of MoE, Key Laboratory of Theoretical Physics of Gansu Province, Gansu Provincial Research Center for Basic Disciplines of Quantum Physics, Lanzhou University, Lanzhou 730000, China\\
    $^5$CSSM, Department of Physics, Adelaide University, South Australia 5005, Australia
}

\begin{abstract}
We solve the three-body Faddeev equations for $K^-d$ scattering with the non-separable $\bar KN$ amplitudes of Hamiltonian effective field theory and a rank-one $NN$ interaction built on the $S$-wave CD-Bonn deuteron, satisfying elastic unitarity. The full solution gives $a_{K^-d}=-1.66+1.42i$~fm corresponding to $\epsilon_{1s}=-874$~eV and $\Gamma_{1s}=997$~eV for kaonic deuterium, consistent with the experimental measurements. The nucleon recoil lowers the $\bar K N$ energy toward the $\Lambda(1405)$, thus enhancing the absorption, while nucleon rescattering compensates this enhancement. The fixed-center approximation can be obtained by turning off both the nucleon recoil and rescattering effects, with a result that deviates only a little from the full solution but violates elastic unitarity.
\end{abstract}

\maketitle

\section{Introduction}\label{sec:intro}

Kaonic atoms provide useful information on the strong interaction between an antikaon and a nucleon near the threshold. The SIDDHARTA measurement of kaonic hydrogen constrains the $K^-p$ interaction at threshold~\cite{SIDDHARTA2011}, and combined measurements of kaonic hydrogen and deuterium can help to study the $K^-n$ interaction. The X-ray yield of kaonic deuterium is extremely low, and dedicated experiments have been prepared both at DA$\Phi$NE and at J-PARC~\cite{SIDDHARTA2013,Curceanu2019,Zmeskal2015,Curceanu2023,Sirghi2024,Sgaramella2024,Clozza2025,Artibani2026}. The SIDDHARTA-2 collaboration has now reported the first measurement for $K^-d$ atoms~\cite{SIDDHARTA2026}, and the ALICE collaboration has also extracted the $K^\pm d$ scattering parameters from femtoscopic correlations~\cite{ALICE2026,Rzesa2024}, with theoretical analyses found in Refs.~\cite{Ramos2026,TorresRincon2026,Feijoo2026}. The strong interaction shifts the level from its purely electromagnetic value and also gives the level a width, since the $\bar KN$ system can decay to $\pi\Sigma$ and $\pi\Lambda$. The scattering length and the level shift can be calculated using the Deser-type relation, the accuracy of which has been examined in Refs.~\cite{Revai2016,Hoshino2017,Doleschall2015,Shevchenko2022,Duerinck2025,Barrett1999,Meissner2006}. The $K^-d$ scattering length and the shift of the 1s level are both of great theoretical interest~\cite{Gal2007,Shevchenko2017,HyodoWeise2022,Ivanov2005,Sibirtsev2004,Barnea2021,Jido2009,Jido2011,Miyagawa2012,Ohnishi2016}.

The effect of nucleon recoil is expected to be important for the $K^-d$ scattering length because the $\Lambda(1405)$ lies less than 30~MeV below the $\bar KN$ threshold and has a width of about 50~MeV~\cite{HyodoJido2012,Liu2020,Mai2021,Pittler2025,Aikawa2023}. In the fixed-center approximation (FCA)~\cite{Barrett1999,Meissner2006,Deloff2000,Kamalov2001,Doring2011,Faber2011,Bayar2026}, the nucleons are static. Even a small shift of the $\bar KN$ energy, caused by the motion of the nucleons in the deuteron, can then make a significant change in the two-body amplitude~\cite{Liu2020}. When the nucleons are allowed to propagate dynamically, they can also rescatter in between kaon collisions, including through the deuteron pole of the $NN$ amplitude. The static FCA omits both dynamical recoil and intermediate $NN$ rescattering. Effective field theory calculations have found sizable cancellations between them in double scattering~\cite{Baru2009} and at the level of one recoil insertion in the resummed multiple-scattering series~\cite{Mai2015}.

For $\pi^-d$ scattering, the pion-nucleon scattering lengths are quite small and so is the recoil correction. Even so, it is almost entirely canceled by the effect of  nucleon rescattering~\cite{Baru2009,ThomasAfnan1973,AfnanThomas1974,ThomasLandau1980,Ericson2002,Kolybasov1976,Faldt1977,Baru2004,Baru2011}. The $K^-d$ scattering length is far more complicated, in that the antikaon-nucleon scattering lengths are both large and complex. This provides a much more interesting example where we can study how much of the large recoil effects are still canceled by the nucleon rescattering.

The strict way to relate the $K^-d$ observables to the two-body amplitudes requires the solution of a three-body problem. The low-energy $K^-d$ system has been studied by solving three-body Faddeev equations with phenomenological or chiral $\bar KN$ interactions~\cite{Revai2016,Hoshino2017,Doleschall2015,Toker1981,Torres1986,Shevchenko2012b,Shevchenko2020,Bahaoui2003,Shevchenko2012,Mizutani2013,ShevchenkoRevai2014}. Here we first revisit this three-body problem using the non-separable $\bar KN$ amplitudes from Hamiltonian effective field theory~\cite{Liu2020,Liu2017}, and then carefully turn off the nucleon recoil and/or rescattering to show their roles in the kaon-deuteron scattering length. We also discuss their influence on elastic unitarity.

\section{Framework}\label{sec:framework}

Before solving the three-body equations for the $K^-d$ scattering, we need to specify the relevant two-body amplitudes. We use the $\bar KN$ amplitudes obtained through an analysis of both $K^-p$ scattering data and lattice QCD spectra using Hamiltonian effective field theory~\cite{Liu2020,Liu2017}. This analysis also yielded two poles with the quantum numbers of the $\Lambda(1405)$. The momentum-dependent Weinberg--Tomozawa 
interaction~\cite{Weinberg1966,Tomozawa1966,Veit:1984jr} is adopted and the relevant parameters can be found in Refs.~\cite{Liu2020,Liu2017}. We follow the notation used in Ref.~\cite{Kamalov2001} and denote amplitudes for $K^-p\to K^-p$, $\bar K^0n\to\bar K^0n$, $K^-n\to K^-n$, and $K^-p\leftrightarrow\bar K^0n$ as $t_p$, $t_0$, $t_n$, and $t_x$, respectively. These amplitudes, $t_{p,0,n,x}(E_{\bar KN},\kappa',\kappa)$,  depend on the initial (final) relative momentum $\kappa$ ($\kappa'$) and the two-body c.m. energy, $E_{\bar KN}$, defined with respect to the $\bar KNN$ threshold. 

For the $NN$ interaction in the $^3S_1$ channel we use a rank-one separable potential, $V_{NN}(q',q)=\lambda\,g(q')\,g(q)$, which is related to the wave function $\phi_d$ and binding energy $B_d=2.22$~MeV of the deuteron in the unitary pole approximation~\cite{Ernst1973}
\begin{equation}
 g(q)=\Bigl(-B_d-\frac{q^2}{m_N}\Bigr)\phi_d(q),\quad
 \lambda^{-1}=\!\int_0^\infty\! dq\,q^2 g(q)\phi_d(q) \, .
 \label{EQ:fw-UPA}
\end{equation}
The $S$-wave component of the CD-Bonn deuteron in Ref.~\cite{Machleidt2001} is used for $\phi_d(q)$, which is normalized as $\int_0^\infty dq\,q^2\phi_d(q)^2=1$. The $t$ matrix at an energy $E_{NN}$, measured from the $NN$ threshold, then factorizes
\begin{equation}
 t_{NN}(E_{NN},q',q)=g(q')\,\tau(E_{NN})\,g(q) \, ,
 \label{EQ:fw-tNN}
\end{equation}
where 
\begin{equation}
\begin{aligned}
 \tau&=\frac{1}{E_{NN}+B_d+i0}+\frac{K}{1-(E_{NN}+B_d)\,K},\\
 K&=\int_0^\infty dq\,q^2\,\frac{\phi_d(q)^2}{E_{NN}-q^2/m_N+i0} \, .
\end{aligned}
 \label{EQ:fw-taureg}
\end{equation}
The first term of $\tau$ is the deuteron pole contribution while the second term is finite and regular at the deuteron pole $E_{NN}=-B_d$, so that one can easily decompose $t_{NN}=t_{NN}^{\rm pole}+t_{NN}^{\rm reg.}$.

Next we briefly describe the framework for solving the three-body equations for $K^-d$ scattering. We label the two nucleons by 1 and 2, and the antikaon by 3. The Hamiltonian of the $\bar KNN$ system is
\begin{equation}
 H=H_0+V_{1}+V_{2}+V_{3} \, ,
 \label{EQ:fw-H}
\end{equation}
where $H_0$ is the three-body kinetic energy. The free propagator is $G_0(E)=(E-H_0+i0)^{-1}$, with the total energy $E$ measured from the $\bar KNN$ threshold. The input of the three-body equations is the set of two-body $t$ matrices embedded in the three-body space
\begin{equation}
 t_i=V_i+V_iG_0t_i\quad(i=1,2,3) \, .
 \label{EQ:fw-embeddedt}
\end{equation}
The subscript $i$ indicates the spectator; for example, $t_1$ and $V_1$ act on $\bar KN_2$ with $N_1$ as the spectator. For the incoming $K^-d$ state we decompose the transition operator into three components $T^{(i)}$ ($i=1,2,3$), where $T^{(i)}$ is the sum of all multiple-scattering sequences whose last interaction is $t_i$. They satisfy the Faddeev equations for $K^-d$ scattering~\cite{Gal2007,Faddeev1960}
\begin{equation}
\begin{aligned}
 T^{(1)}&=t_1+t_1G_0\bigl(T^{(2)}+T^{(3)}\bigr),\\
 T^{(2)}&=t_2+t_2G_0\bigl(T^{(1)}+T^{(3)}\bigr),\\
 T^{(3)}&=t_3G_0\bigl(T^{(1)}+T^{(2)}\bigr).
\end{aligned}
 \label{EQ:fw-faddeev}
\end{equation}

We project Eq.~\eqref{EQ:fw-faddeev} onto the charge basis
\begin{equation}
 |C_1\rangle=|K^-p_1n_2\rangle,\;\;
 |C_2\rangle=|K^-n_1p_2\rangle,\;\;
 |X\rangle=|\bar K^0n_1n_2\rangle \, .
 \label{EQ:fw-basis}
\end{equation}
We retain the $NN$ interaction only in the ${}^3S_1$ channel, and thus in this basis $t_3$ can be simplified as
\begin{equation}
 t_3=\frac{t_{NN3}}{2}
 \begin{pmatrix}1&-1&0\\-1&1&0\\0&0&0\end{pmatrix} \, .
 \label{EQ:fw-NN-matrix}
\end{equation}
Here $t_{NN3}=4\pi \delta^3(\bm p_3-\bm p_3^\prime)\,t_{NN}$ is the two-body amplitude, $t_{NN}$,  embedded with the momentum conservation of the 3rd particle as the spectator and similarly for $t_{p1}$, $t_{n2}$, and so on in the following context. The matrix elements for $T^{(i)}$ are
\begin{equation}
 T^{(i)}_{AB}(E;\bm k',\bm q';\bm k,\bm q)\equiv
 \langle A,\bm k',\bm q'|\,T^{(i)}\,|B,\bm k,\bm q\rangle \, ,
 \label{EQ:fw-kernel}
\end{equation}
where $\bm k$ is the kaon momentum relative to the $NN$ pair and $\bm q$ is the momentum of the first nucleon in the $NN$ c.m.\ frame. 
\begin{figure*}[tb]
 \centering
 \includegraphics[width=.66\textwidth]{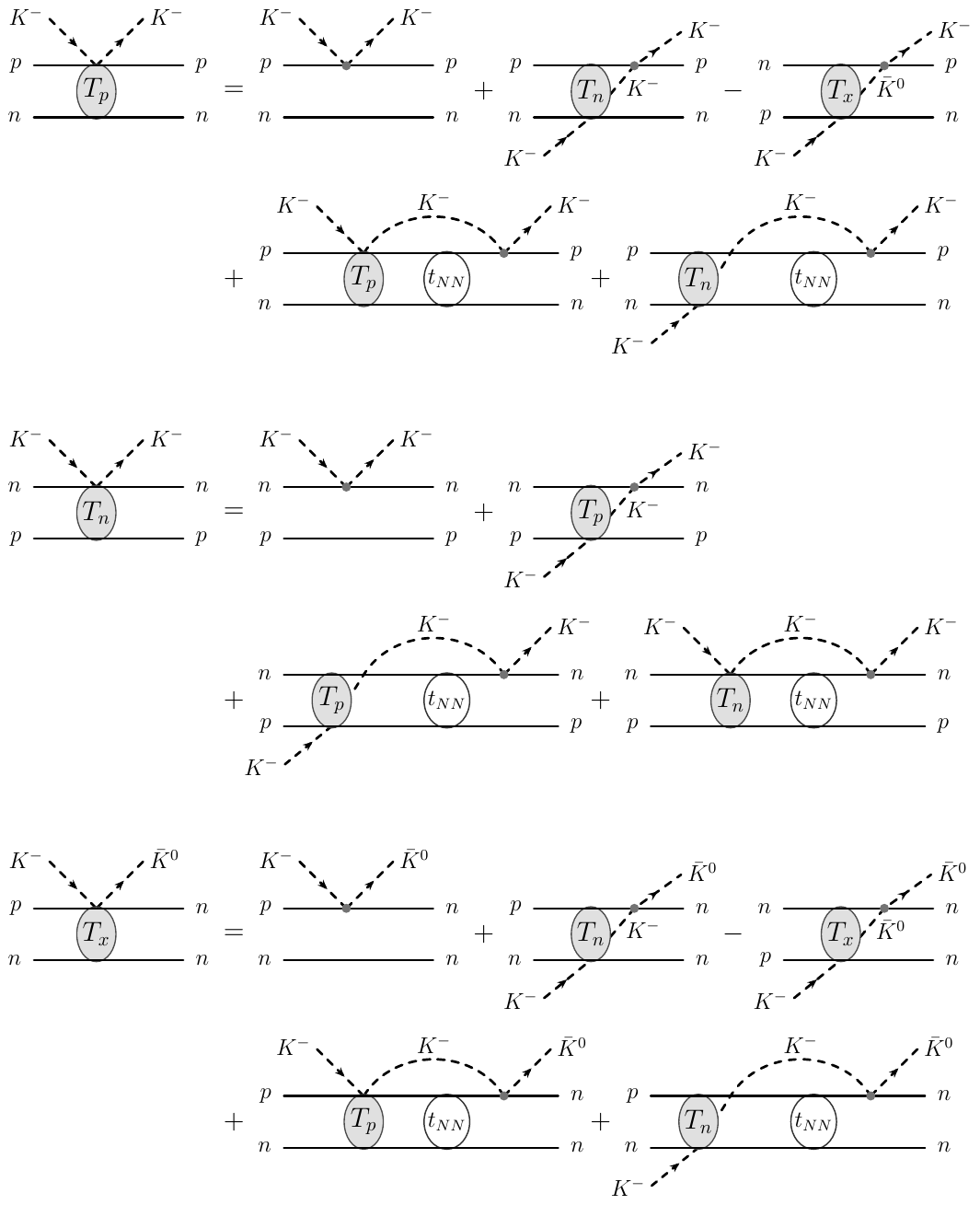}
 \caption{Diagrammatic representation of Eq. ~\eqref{EQ:fw-four}, with $T_{3p}$ substituted from its last line. Solid and dashed lines are nucleons and the antikaon, respectively. In each equation the first row has the structure of the FCA equations~\cite{Ramos2026,Kamalov2001}, and in the second row the two nucleons interact between two kaon collisions. The spectator indices and the exchange operator $R$ are not shown.}
 \label{fig:fw-diagrams}
\end{figure*}

The incoming $K^-d$ state with kaon momentum $\bm k$ is
\begin{equation}
 |K^-d,\,\bm k\rangle=\int\frac{d^3q}{4\pi}\,
 \frac{|C_1;\bm k,\bm q\rangle-|C_2;\bm k,\bm q\rangle}{\sqrt2}\,\phi_d(\bm q) \, ,
 \label{EQ:fw-instate}
\end{equation}
normalized as $\langle K^-d,\,\bm k'|K^-d,\,\bm k\rangle=4\pi\,\delta^3(\bm k'-\bm k)$. The interchange symmetry of two nucleons can help simplify the three-body equations (\ref{EQ:fw-faddeev}). Nucleon interchanges change the momenta $\bm q\to -\bm q$, $\bm k\to \bm k$, and we define a function operator $R$: $(RF)(\bm k,\bm q, \ldots)\equiv F(\bm k,-\bm q,\ldots)$. For example, $R\phi_d=\phi_d$, since the parity of the deuteron is $+1$. To obtain the $K^-d$ scattering $T$ matrix, we need the following definitions
\begin{equation}
\begin{aligned}
 T_p&=T^{(1)}_{C_2C_2}-R T^{(2)}_{C_1C_2},&
 T_n&=T^{(2)}_{C_2C_2}-R T^{(1)}_{C_1C_2},\\
 T_x&=R T^{(1)}_{XC_2}-T^{(2)}_{XC_2},&
 T_{3p}&=T^{(3)}_{C_2C_2}-R T^{(3)}_{C_1C_2} \, ,
\end{aligned}
 \label{EQ:fw-reduced}
\end{equation}
which describe the subprocesses with a last $\bar KN$ collision in the proton, neutron, or charge-exchange component, and a last $NN$ collision, respectively. The neutral $NN$ counterpart, $T_{3x}\equiv R T^{(3)}_{XC_2}-T^{(3)}_{XC_2}$, vanishes because only the isoscalar, $S$-wave $NN$ interaction is considered in our work. Substituting into Eq.~\eqref{EQ:fw-faddeev} with the interchange symmetry, one obtains
\begin{equation}
\begin{aligned}
 T_p&=t_{p1}+t_{p1}G_0(T_n+T_{3p})-t_{x1}G_0T_x,\\
 T_n&=t_{n2}+t_{n2}G_0(T_p+T_{3p}),\\
 T_x&=t_{x2}+t_{x2}G_0R(T_n+T_{3p})-t_{02}G_0RT_x,\\
 T_{3p}&=t_{NN3}G_0(T_p+T_n).
\end{aligned}
 \label{EQ:fw-four}
\end{equation}
If the $T_{3p}$ terms were set to zero, these equations would have the same structure as the FCA approximations~\cite{Ramos2026,Feijoo2026,Kamalov2001}. Figure~\ref{fig:fw-diagrams} shows Eq.~\eqref{EQ:fw-four} in diagrammatic form, where $T_{3p}$ has been substituted with the formula in the last line. The detailed integral form of the above equations is presented in Appendix~\ref{sec:intForm}.

Finally we can obtain the $K^-d$ scattering amplitude
\begin{equation}
\begin{aligned}
 &T_{K^-d}(E,\bm k',\bm k)=\langle K^-d,\,\bm k'|\,T^{(1)}+T^{(2)}\,|K^-d,\,\bm k\rangle\\
 &\quad=\int\frac{d^3q'}{4\pi}\,\frac{d^3q}{4\pi}\,
 \phi_d^*(\bm q')\,\big[T_{p}(E;\bm k',\bm q';\bm k,\bm q)\\
 &\qquad\quad+T_{n}(E;\bm k',\bm q';\bm k,\bm q)\big]\,\phi_d(\bm q) \, ,
\end{aligned}
 \label{EQ:TKd}
\end{equation}
and the $K^-d$ scattering length at threshold with $E=-B_d$ and $\bm k=\bm k'=0$ is given by
\begin{equation}
 a_{K^-d}=-\pi\mu_{Kd}\, T_{K^-d}(-B_d,0,0).
 \label{EQ:project}
\end{equation}
\begin{table*}[tb]
 \caption{Comparison of our threshold results with the SIDDHARTA-2~\cite{SIDDHARTA2026} and ALICE ~\cite{ALICE2026} measurements. ALICE quotes the Coulomb-modified femtoscopic parameter. Our four scenarios I, II, III, and IV are obtained from the full equations with no replacement, only the third replacement, the last two replacements, and all three replacements in Eq. (\ref{eq:static}), respectively.}
 \label{tab:main}
 \begin{ruledtabular}
 \begin{tabular}{lcccccc}
 Scenario & $G_0$ & $t_{\bar K N}$  & $V_{NN}$ & $a_{K^-d}$ (fm) & $\epsilon_{1s}$ (eV) & $\Gamma_{1s}$ (eV) \\
 \hline
 I (full three-body solution)  &full & full &  full & $-1.66+1.42i$ & $-874$ & ~997 \\
 II (recoil effects without rescatterings) & full & full & none & $-0.20+3.10i$ & $-823$ & 2758 \\
 III & full & static & none  & $-1.09+1.63i$ & $-708$ & 1317 \\
 IV (fixed-center approximation)  & static & static & none & $-1.55+1.60i$ & $-861$ & 1143 \\
 \hline
 SIDDHARTA-2~\cite{SIDDHARTA2026} & & & & --- & $-810.9\pm24.5\pm2.1$ & $812\pm97\pm33$ \\
 \multicolumn{7}{l}{ALICE~\cite{ALICE2026}: \qquad\qquad\qquad $a_{K^-d}=(-1.44\pm0.15^{+0.10}_{-0.10})+i\,(1.34\pm0.33^{+0.21}_{-0.15})$~fm} \\
 \end{tabular}
 \end{ruledtabular}
\end{table*}

\section{Nucleon recoil and rescattering effects}\label{sec:results}

If one were to remove both the recoil and $NN$ rescattering effects in the calculation, one would obtain the simpler FCA of $K^-d$ scattering from the complicated three-body solution. In this section, we show that both the recoil and rescattering effects are large but they mostly cancel each other in calculations of the $K^-d$ scattering length. We will carefully discuss their separate roles as well as their synergies.  

In detail we can derive the expressions for FCA after the following 3 replacements in Eq. (\ref{EQ:TKd})~\cite{Kamalov2001}:
\begin{equation}
\begin{aligned}
 G_0(E;k,q)&\to-\frac{2m_K}{k^2},\\
 t_{\bar K N}(E_{\bar K N},\kappa',\kappa)&\to t_{\bar K N}(0,0,0),\\
 V_{NN}&\to 0,
\end{aligned}
 \label{eq:static}
\end{equation}
where 
\begin{itemize}
    \item (i) the three-body propagator $G_0$ of Eq.~\eqref{EQ:app-G0} contains the nucleon kinetic energy $q^2/m_N$ and the binding energy $B_d$, while in the static approximation it becomes the propagator of a kaon between absolutely fixed nucleons; 
\item (ii) the full $\bar KN$ amplitudes contain the dependence on the pair energies and momenta, while in the static limit they are replaced by their threshold values which are proportional to the scattering lengths; \item (iii) the absence of the $NN$ interaction $V_{NN}$ leads to no nucleon rescattering, since $t_{NN}\to 0$. 
\end{itemize}
The first two replacements turn off the nucleon recoil effects whereas the last one drops the $NN$ rescattering.

In this work, we consider four different scenarios which serve to reveal the effects of nucleon recoil and $NN$ rescattering. We present them as a sequence of scenarios obtained from the three-body equations~\eqref{EQ:fw-four} by removing one ingredient at a time. In detail, Scenarios I, II, III, and IV are obtained from the full equations with no replacement, only the third replacement, the last two replacements, and all three replacements in Eq. (\ref{eq:static}), respectively.

Table~\ref{tab:main} collects the threshold results. In our full three-body results (Scenario I), $a_{K^-d}=-1.66+1.42i$ fm, which agrees with the ALICE extraction \cite{ALICE2026} within 1$\sigma$. The level shift and width of kaonic deuterium are defined as $\epsilon_{1s}=E_C-\operatorname{Re}E_{1s}$ and $\Gamma_{1s}=-2\operatorname{Im}E_{1s}>0$ with $E_C$ the purely electromagnetic $1s$ energy~\cite{SIDDHARTA2026}. These are obtained from $a_{K^-d}$ using the summed-up Deser formula~\cite{Shevchenko2022,Baru2009}. Our full three-body results give $\Gamma_{1s}=997.2$~eV and $\epsilon_{1s}=-873.7$~eV, which are consistent with the SIDDHARTA-2 experiment~\cite{SIDDHARTA2026} and in line with earlier three-body calculations~\cite{Revai2016,Hoshino2017,Doleschall2015,Shevchenko2012,ShevchenkoRevai2014}.

Comparing Scenarios I, II, and IV of Table~\ref{tab:main}, we notice that: I. switching off $NN$ rescattering {\em or } II. then switching off the recoil effect changes $a_{K^-d}$ a great deal, by $+1.46+1.68i$ and then a further $-1.35-1.50i$ fm.  The recoil contributions are large, primarily because the existence of the $\Lambda(1405)$ enhances the imaginary part of the isoscalar $\bar K N$ amplitude below threshold~\cite{Liu2020}. However, the rescattering and recoil effects cancel each other, so that the FCA results in Scenario IV are also not far away from the experimental measurements.  Comparing the differences between Scenarios II and III and III and IV, 
$a_{K^-d}$ changes by $-0.89-1.47i$ and $-0.46-0.03i$ fm. This clearly shows that the main change in the imaginary part between the full and static calculations arises from the recoil effects in the $\bar KN$ amplitudes.  

In the case of the $\pi^-d$ scattering length, the static approximation is known to work well~\cite{Baru2004,Baru2011}. Rescattering in the $\pi^-d$ amplitude is dominated by isovector $\pi N$ scattering, where the leading recoil corrections cancel; S-wave $NN$ rescattering plays no role there because of the Pauli principle~\cite{Baru2004}. For the isoscalar $\pi N$ interaction, these corrections are suppressed by the small isoscalar $\pi N$ length, but the leading recoil correction is also canceled by the $NN$ rescattering. %
For the $K^-d$ case, where the meson-baryon scattering amplitudes are much larger, an expansion in $m_K/m_N$ was used in Ref.~\cite{Mai2015}, with one recoil insertion in the resummed static series showing the same pattern of a large $NN$ rescattering term canceling against the recoil terms. Our work shows that, when summed to all orders, around 90\% of the recoil and rescattering effects cancel for the $K^-d$ scattering length.

\begin{figure}[tb]
 \centering
 \includegraphics[width=0.450\textwidth]{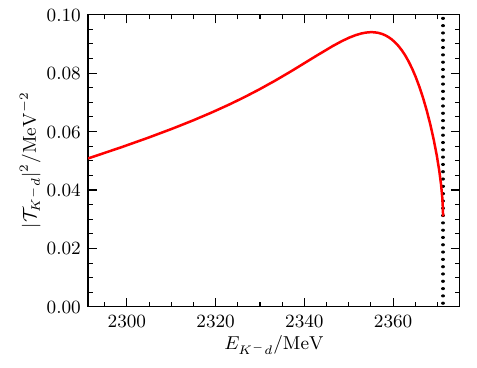}
 \caption{Squared modulus $|\mathcal T_{K^-d}|^2$ of the $K^-d$ amplitude for the full three-body solution (Scenario~I) as a function of the total energy $E_{K^-d}$. The vertical dotted line marks the $K^-d$ threshold.}
 \label{fig:TvsE}

\end{figure}

We introduce the off-shell amplitude with the normalization of Ref.~\cite{Feijoo2026}
\begin{equation}
    \mathcal T_{K^-d}(E_{K^-d})=4\pi^2 \frac{E_{K^-d}\mu_{Kd}}{m_d}\,T_{K^-d}(E,0,0) \, ,
\end{equation}
where $E_{K^-d}=E+m_K+2m_N$ is the total energy. The off-shell $K^-d$ amplitude can be used to study reactions such as $pp\to d\bar K^0K^+$ and $K^-d\to\pi\Sigma n$, where the line shape of the $\Lambda(1405)$ can be probed ~\cite{Sibirtsev2004,Jido2009,Jido2011,Miyagawa2012,Ohnishi2016}. We plot $|\mathcal T_{K^-d}|^2$ in Fig.~\ref{fig:TvsE}, which shows a clear peak corresponding to the $\Lambda(1405)$.

Following Ref.~\cite{Feijoo2026}, the inverse on-shell $S$-wave amplitude can be expanded at small $E=-B_d+k^2/(2\mu_{Kd})$
\begin{equation}
\begin{aligned}
 \frac{-1}{\pi\mu_{Kd}\,T_{K^-d}}=\frac{1}{a_{K^-d}}+\frac{r_0}{2}\,k^2-i\,\mathcal U\,k+\cdots \, .
\end{aligned}
 \label{eq:ere}
\end{equation}
Elastic unitarity in the $K^-d$ channel requires that the unitary factor $\mathcal U$ should be 1~\cite{Feijoo2026}.  Our full three-body solution gives $\mathcal U_{\rm I}=1.00$, consistent with elastic unitarity. Scenario II yields $\mathcal U_{\rm II}\simeq 0$, since there is no intermediate $K^-d$ state.
Scenario IV yields $\mathcal U_{\rm IV}=0.71-0.11i$, similar to the values 0.69 and 0.62 quoted in Ref.~\cite{Feijoo2026} for the FCA with two chiral $\bar KN$ models.

We have seen from Fig.~\ref{fig:TvsE} that the threshold $K^-d$ amplitude has less than half the magnitude of the peak, because of the existence of the $\Lambda(1405)$. If the binding energy, $B_d$, of the deuteron were larger, the effective energy of the $\bar K N$ subsystem would decrease and could even pass by the $\Lambda(1405)$ peak. It is interesting to investigate whether in that case the full three-body solution and the FCA would differ more or less. Furthermore, do they approach each other as the binding energy goes to zero? To further understand the recoil and rescattering effects, we vary $B_d$ on a path along which the $NN$ system is rescaled self-similarly. In detail, the deuteron wave function is replaced by
\begin{equation}
 \phi_d^{(s)}(q)=s^{-3/2}\,\phi_d(q/s),\qquad
 s=\bigl(B_d/B_d^{\rm phys}\bigr)^{1/2} \, ,
 \label{eq:path}
\end{equation}
where $B_d^{\rm phys}=2.22$~MeV, and $g$ and $\lambda$ are rebuilt from Eq.~\eqref{EQ:fw-UPA} with the new $B_d$.
 
\begin{figure}[tb]
 \centering
 \includegraphics[width=\columnwidth]{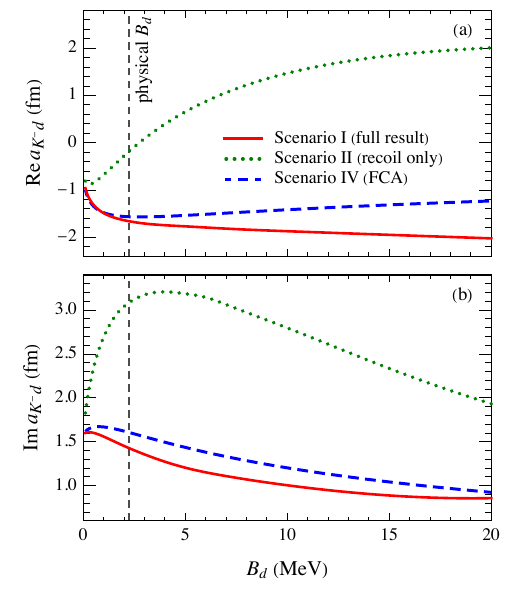}
 \caption{Real and imaginary parts of $a_{K^-d}$ versus the binding energy of the deuteron along the self-similar path of Eq.~\eqref{eq:path}. The thin vertical dashed line marks the physical $B_d$. Red solid, green dotted, and blue dashed lines represent {full three-body solution (Scenario~I), recoil effects without the inclusion of rescattering (Scenario~II), and FCA (Scenario~IV)}, respectively. }
 \label{fig:aBd}
\end{figure}

\begin{figure}[tb]
 \centering
 \includegraphics[width=\columnwidth]{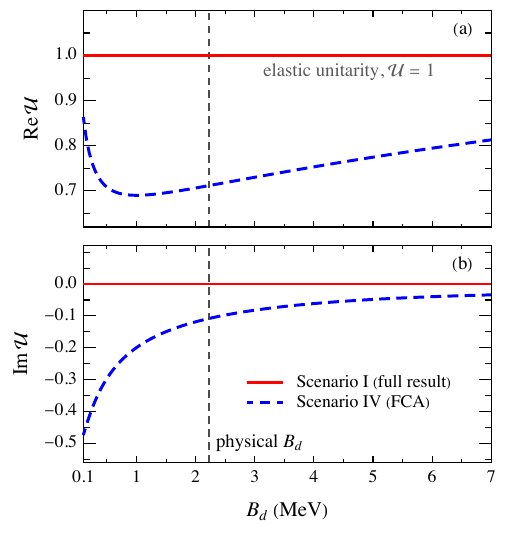}
 \caption{Real and imaginary parts of the unitary factor $\mathcal U$ versus the deuteron binding energy along the path of Eq.~\eqref{eq:path}. The thin vertical dashed line marks the physical $B_d$. Red solid and blue dashed lines represent {full three-body solution (Scenario~I) and FCA (Scenario~IV)}, respectively. }
 \label{fig:UBd}
\end{figure}

Fig.~\ref{fig:aBd} shows $a_{K^-d}$ for $0.1\le B_d\le20$~MeV. The dotted curve for Scenario II in Fig.~\ref{fig:aBd}(b) shows the peak of $\Lambda(1405)$ in the imaginary part of $a_{K^-d}$ with the recoil effects included but no $NN$ rescattering. On the other hand, there are no such peaks in the other two scenarios. The difference between the full three-body solution and the FCA is not very big even for larger $B_d$, which shows that the larger recoil and rescattering effects still cancel each other quite effectively for the $K^-d$ scattering length. Fig.~\ref{fig:UBd} shows the unitary factor along the same path. The three-body equations give the correct $\mathcal U=1$, irrespective of the value of $B_d$, while that for the FCA depends strongly on $B_d$. 

As we also see in Fig.~\ref{fig:aBd}, in the very weakly bound limit, where the binding energy approaches zero, the full three-body solution and the FCA provide scattering lengths $a_{K^-d}$ which are very close to each other. Nevertheless, the imaginary part of $\mathcal U$ for FCA still deviates significantly from $0$, even for tiny $B_d$ -- see Fig.~\ref{fig:UBd}(b). This suggests that the cancellation between the recoil and rescattering effects is good for zero kaon momentum, $k$, but would become worse for finite kaon momentum, since $\mathcal U$ is related to the derivative with respect to $k$.

\section{Summary}\label{sec:summary}

We have obtained the $K^-d$ scattering amplitude by solving the full Faddeev equations using antikaon-nucleon interactions tested against experimental and lattice QCD data. The full three-body solution provides the scattering length $a_{K^-d}=-1.66+1.42i$ fm and $\epsilon_{1s}=-874$~eV and $\Gamma_{1s}=997$~eV for the kaonic deuterium ground state. The results also provide a satisfactory description of the ALICE extraction ($\sim1\sigma$) \cite{ALICE2026} and SIDDHARTA-2 measurement ($\sim2\sigma$) \cite{SIDDHARTA2026}. Our solution has good analytical properties. For example, it respects elastic unitarity.

At threshold the FCA is quite close to the full three-body scattering length, deviating by around 10\%, but breaks elastic unitarity by as much as 30\%. Nucleon recoil lowers the $\bar KN$ energy toward the $\Lambda(1405)$ and thus increases the absorption significantly, but nucleon rescattering compensates this increase. The effects of $NN$ rescattering on $a_{K^-d}$ are much larger than those on $a_{\pi^-d}$. The exact scattering length and that calculated in FCA coincide as the deuteron binding energy tends to zero. Moreover, the difference does not change too much as the effective energy of $\bar K N$ passes by the $\Lambda(1405)$, which shows that the recoil and rescattering effects more or less cancel each other for $a_{K^-d}$ even if they become larger.

\section*{Acknowledgments}
This work is supported by the National Natural Science Foundation of China under Grants No. 12335001,  No. 12175091,  No. 12247101, and the ``111 Center'' under Grant No. B20063. This research is supported by the University of Adelaide and by the Australian Research Council through Discovery Projects DP230101791 (AWT).

\appendix
\section{Detailed integral form of equations for the \texorpdfstring{$K^-d$}{K- d} scattering}\label{sec:intForm}
	
	With the mass combinations
	\begin{equation}
		\mu_1=\mu_2=\frac{m_N(m_K+m_N)}{2m_N+m_K},\qquad
        \mu_3=\frac{2m_N m_K}{2m_N+m_K},
		\label{EQ:masses}
	\end{equation}
	the free three-body propagator is
	\begin{equation}
		G_0(E;k,q)=\left[E-\frac{k^2}{2\mu_3}-\frac{q^2}{m_N}+i0\right]^{-1} \, .
		\label{EQ:app-G0}
	\end{equation}
	In the three-body c.m.\ frame the momenta of three particles for $|\bar K NN, \bm k, \bm q\rangle$ are
	\begin{equation}
		\bm p_1=-\frac12\bm k+\bm q,\qquad
		\bm p_2=-\frac12\bm k-\bm q ,\qquad
		\bm p_3=\bm k \, ,
		\label{EQ:jacobi}
	\end{equation}
	respectively. To calculate the $K^-d$ scattering $T$ matrix, we only need the $T_p, T_n,...$ convoluted with the incoming deuteron wave function
	\begin{equation}
		T_{a,d}(E;\bm k',\bm q';\bm k)\equiv
		\int\frac{d^3q}{4\pi}\,T_a(E;\bm k',\bm q';\bm k,\bm q)\,\phi_d(\bm q).
		\label{EQ:fw-conv}
	\end{equation}
	We denote $T_{a,d}(E;\bm k',\bm q';\bm k)$ as $T_{a,d}(\bm k',\bm q')$, and Eq.~\eqref{EQ:fw-four} then provides 
\begin{widetext}
	\begin{align}
		T_{p,d}(\bm k',\bm q')
		={}&t_{p}\bigl(E_1^{\prime},\bm \kappa_1^\prime,\bm \kappa_1 \bigr)\,\phi_d\bigl(\bm Q_1\bigr)\notag\\
		&+\int\frac{d^3 k^{\prime\prime}}{4\pi}\,t_{p}\bigl(E_1^{\prime},\bm \kappa_1^\prime,\bm \kappa_1^{\prime\prime} \bigr)\,G_0(E; k^{\prime\prime},Q_1^{\prime\prime})\,
		\bigl[T_{n,d}(\bm k^{\prime\prime},\bm Q_1^{\prime\prime})+T_{3p,d}(\bm k^{\prime\prime},\bm Q_1^{\prime\prime})\bigr]\notag\\
		&-\int\frac{d^3 k^{\prime\prime}}{4\pi}\,t_{x}\bigl(E_1^{\prime},\bm \kappa_1^\prime,\bm \kappa_1^{\prime\prime} \bigr)\,G_0(E; k^{\prime\prime},Q_1^{\prime\prime})\,
		T_{x,d}(\bm k^{\prime\prime},\bm Q_1^{\prime\prime}),
		\label{EQ:fw-int-p}\\[.4em]
		T_{n,d}(\bm k',\bm q')
		={}&t_{n}\bigl(E_2^{\prime},\bm \kappa_2^\prime,\bm \kappa_2 \bigr)\,\phi_d\bigl(\bm Q_2\bigr)\notag\\
		&+\int\frac{d^3 k^{\prime\prime}}{4\pi}\,t_{n}\bigl(E_2^{\prime},\bm \kappa_2^\prime,\bm \kappa_2^{\prime\prime} \bigr)\,G_0(E;k^{\prime\prime},Q_2^{\prime\prime})\,
		\bigl[T_{p,d}(\bm k^{\prime\prime},\bm Q_2^{\prime\prime})+T_{3p,d}(\bm k^{\prime\prime},\bm Q_2^{\prime\prime})\bigr],
		\label{EQ:fw-int-n}\\[.4em]
		T_{x,d}(\bm k',\bm q')
		={}&t_{x}\bigl(E_2^{\prime},\bm \kappa_2^\prime,\bm \kappa_2 \bigr)\,\phi_d\bigl(\bm Q_2\bigr)\notag\\
		&+\int\frac{d^3 k^{\prime\prime}}{4\pi}\,t_{x}\bigl(E_2^{\prime},\bm \kappa_2^\prime,\bm \kappa_2^{\prime\prime} \bigr)\,G_0(E;k^{\prime\prime},Q_2^{\prime\prime})\,
		\bigl[T_{n,d}(\bm k^{\prime\prime},-\bm Q_2^{\prime\prime})+T_{3p,d}(\bm k^{\prime\prime},-\bm Q_2^{\prime\prime})\bigr]\notag\\
		&-\int\frac{d^3 k^{\prime\prime}}{4\pi}\,t_{0}\bigl(E_2^{\prime},\bm \kappa_2^\prime,\bm \kappa_2^{\prime\prime} \bigr)\,G_0(E;k^{\prime\prime},Q_2^{\prime\prime})\,
		T_{x,d}(\bm k^{\prime\prime},-\bm Q_2^{\prime\prime}),
		\label{EQ:fw-int-x}\\[.4em]
		T_{3p,d}(\bm k',\bm q')
		={}&\int\frac{d^3 q^{\prime\prime}}{4\pi}\,t_{NN}\bigl(E_3^\prime, \bm q',\bm q^{\prime\prime}\bigr)\,G_0(E;k',q^{\prime\prime})\,
		\bigl[T_{p,d}(\bm k',\bm q^{\prime\prime})+T_{n,d}(\bm k',\bm q^{\prime\prime})\bigr] \, ,
		\label{EQ:fw-int-3p}
	\end{align}
	where 
	\begin{align}
		E_i^\prime=E-\frac{p_i^{\prime 2}}{2\mu_i},\qquad
		\bm \kappa_i^{(\prime,\prime\prime)}\equiv\bm k^{(\prime,\prime\prime)}+\frac{m_K\bm p_i'}{m_N+m_K},\qquad
		\bm Q_1^{(\prime\prime)}\equiv \bm q'+\frac{\bm k^{(\prime\prime)}-\bm k'}{2},\qquad
		\bm Q_2^{(\prime\prime)}\equiv \bm q'-\frac{\bm k^{(\prime\prime)}-\bm k'}{2}.
		\label{EQ:fw-Q}
	\end{align}
	The arguments $-\bm Q_2^{\prime\prime}$ in Eq.~\eqref{EQ:fw-int-x} carry
	out the exchange operator $R$ of Eq.~\eqref{EQ:fw-four}. In our case, we only consider $S$-wave two-body $t$ matrices. %
    After solving the above equations, one can obtain the $K^-d$ scattering $T$ matrix
\begin{equation}
 \begin{aligned}
  T_{K^-d}(E,\bm k',\bm k)
  &=
 \int\frac{d^3q'}{4\pi}\,
 \phi_d^*(\bm q')\,\big[T_{p,d}(E;\bm k',\bm q';\bm k)+T_{n,d}(E;\bm k',\bm q';\bm k)\big].
 \end{aligned}
 \label{EQ:app-TKd}
\end{equation}
\end{widetext}

\end{document}